\documentclass[preprint2]{aastex701}

\usepackage{graphicx}
\usepackage[suffix=]{epstopdf}
\usepackage{natbib}
\usepackage{amsmath}
\usepackage{url}
\usepackage{xspace}
\usepackage{xcolor}

\providecommand{\e}[1]{\ensuremath{\times 10^{#1}}}

\newcommand{\gaia}{\textit{Gaia}\xspace}
\newcommand{\kepler}{\textit{Kepler}\xspace}
\newcommand{\ktwo}{\textit{K2}\xspace}
\newcommand{\bprp}{\ensuremath{G_{\rm BP}-G_{\rm RP}}\xspace}
\newcommand{\prot}{\ensuremath{P_{\rm rot}}\xspace}

\begin{document}

\title{The Gaia DR4 View of the Field Star Rotation Gap}

\author[0000-0002-0637-835X]{James R. A. Davenport}
\affiliation{Department of Astronomy and the DiRAC Institute, University of Washington, 3910 15th Avenue NE, Seattle, WA 98195, USA}
\email{jrad@uw.edu}

\begin{abstract}
Surface rotation via starspot modulations contains information about the ages of stars, since stars have long been thought to steadily lose angular momentum over time. The field of ``gyrochronology'', calibrated through benchmark open clusters, has revealed this spin-down evolution is not constant over time. Here we explore a sample of rotation periods for 1.6 million field stars within 500\,pc of the Sun from \gaia DR4. The enigmatic long-period gap, first seen in \kepler data, is recovered in remarkable detail. For stars crossing this gap, we find a weak decline in their starspot amplitudes. A new phenomenological gyrochronology model is presented, which includes a stall-and-resume prescription to account for the gap. Importantly, this model can both describe the well studied open cluster rotation tracks, and broadly reproduce the field star distribution.
\end{abstract}


\section{Introduction}

For field stars with no other constraints from e.g. surface chemistry or stellar cluster membership, rotation has emerged as one of the most promising age indicators \citep{soderblom2010}. Angular momentum is steadily lost through winds, causing main sequence stars to steadily slow their rotation over their lifetimes \citep{skumanich1972}. Open clusters have provided important calibration for this ``gyrochronology''  clock \citep{barnes2003,barnes2007,mamajek2008}. Starspots produce $\sim$1\% modulations in light curves as stars rotate, giving a robust way to directly measure stellar rotation for large samples of stars. 
High precision photometry, especially from the \kepler mission \citep{borucki2010}, have produced rotation period estimates for tens of thousands of stars, revolutionizing the study of stellar rotation and gyrochronology.

The gyrochronology clock is not easy to read, however, since it is governed by initial conditions (e.g. pre-main sequence rotation), metallicity dependence on wind torques, and new stellar physics. For example, older stars seem to experience a loss of wind-driven braking \citep{van-saders2016,van-saders2018}. Benchmark young open clusters of different ages show overlapping rotation sequences \citep[e.g.][]{curtis2019,douglas2019}. Most curiously, \citet{mcquillan2013} found that low-mass field stars, with presumably a wide range of age and metallicity, show a ``gap'' in their rotation period distribution, which was found to extend to G and K dwarfs \citep{mcquillan2014, gordon2021}. 

The rotation period gap was initially suspected to be an imprint of the local star formation history \citep[e.g.][]{mcquillan2013,davenport2017}, but this would imply a sharp dearth of stars across the Milky Way at $\sim$600 Myr, not supported by other observations \citep{davenport2018}. The gap could be caused by a lack of detectable surface starspots at a given age, due to transition in the underlying stellar dynamo generation \citep{reinhold2019}, but this is in tension with seemingly normal spot properties measured for the stars within the gap. 
Newer evidence from older open clusters indicates that stellar spin-down ``stalls'' \citep[e.g.][]{curtis2019,curtis2020}. This stall has been mapped as a function of age and stellar mass \citep{david2022}, naturally explaining the overlapping rotation sequences seen in younger clusters. The prevailing explanation for this spin-down stall is core--envelope coupling \citep{spada2020,cao2023}, which would temporarily decrease the efficiency of winds to slow the stars rotation.

\begin{figure*}[!th]
\centering
\includegraphics[width=6.25in]{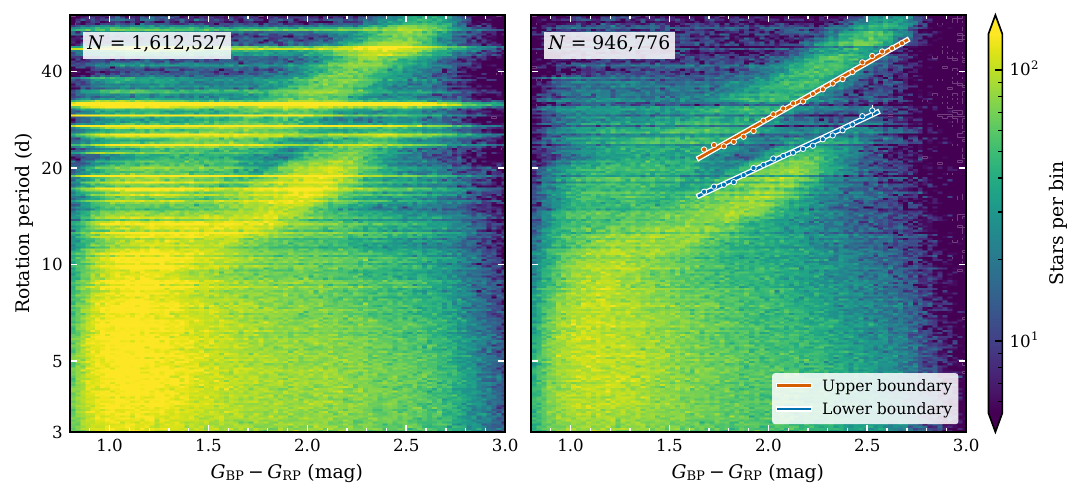}
\caption{
Left: Rotation period versus color for 1,612,527 main sequence stars within 500\,pc from \gaia DR4. The horizontal stripes are spurious periods due to the \gaia scanning law. 
Right:  946,776 stars remaining after our quality cuts described in the text. The rotation period gap first reported by \citet{mcquillan2013} is clearly recovered as a diagonal dearth of stars. Measured locations of the lower and upper edges of the gap are shown with a log--linear fit to each edge (blue and orange lines).
}
\label{fig1}
\end{figure*}

While stalled braking can reasonably explain the behavior observed in the handful of benchmark open clusters, it does not necessarily reproduce the gap observed field stars. A period of stalled braking would naturally produce a ``pile up'' of stars of various ages at a given rotation period \citep{david2022}. To produce the observed gap, stars would then experience a comparable ``jump'' in their spin-down \citep{lu2022} -- in other words, a phase of spin-down that is stronger than predicted given their age. Gyrochronology evolution models (i.e. ``gyrochrones'') must therefore account for both a stall-and-jump (or stall-and-resume) behavior to simultaneously explain both the field and cluster samples. Despite continued advances in gyrochrones \citep[e.g.][]{bouma2023,spada2026}, modeling the field gap remains elusive. Larger samples of rotating stars, particularly at a wide range of mass, age, and metallicity, are needed.

In this paper we present a first look at the rotation period gap using \gaia DR4. In Section \ref{sec:data} we describe our sample of 1.6 million nearby main sequence field stars with DR4 rotation periods. In Section \ref{sec:gap} we trace the edges of the gap and examine the starspot amplitudes of stars on either side of it. In Section \ref{sec:model} we introduce a simple modification to a classical gyrochronology relation, which we call the ``stall-down'' model, and fit it to benchmark open clusters. In Section \ref{sec:test} we show that this model, unlike a classical gyrochrone fit to the same clusters, produces a gap when projected onto a smooth age distribution of simulated field stars. We discuss the limitations of this catalog-level exploration, and the next steps, in Section \ref{sec:discussion}.

\section{The Gaia DR4 Rotation Sample}
\label{sec:data}

Rotation periods in this study come from the catalog of active stars provided by \gaia DR4 \citep{fabricius2026,distefano2026}. Gaia DR4 provides light curves for over 2 billion stars over a 5.1 year baseline observing baseline, using an improved version of the pipeline from previous \gaia data releases \citep{lanzafame2018,distefano2023}. 
The active star catalog contains 17 million candidate rotation periods, which \citet{distefano2026} divide into three samples by their level of independent confirmation: a ``Gold'' sample of 7.5 million stars whose period is recovered in at least two time-separated observing segments, a ``Silver'' sample of 4.0 million recovered in a single segment, and a ``Bronze'' sample of 5.6 million whose period is detected only from the full time series. Comparing to periods in the literature, they find agreement for 69\%, 56\%, and 50\% of the Gold, Silver, and Bronze samples, respectively. While the scale of this dataset is clearly a landmark for rotation period studies, it requires careful selection for ensemble analysis.  

We use the \texttt{best\_rotation\_period} provided for each star. The catalog also contains candidate activity cycle periods, which we exclude from our analysis here. We adopt \texttt{mean\_fit\_amplitude}, the mean fitted amplitude averaged over all observing segments the period signal was detected in , as our metric for the rotational modulation amplitude.

To construct a sample of bright, nearby stars with robust periods, we initially selected stars from the \texttt{gaiadr4.vari\_rotation\_modulation} table with the following criteria:
\texttt{parallax} $\varpi > 2$\,mas (i.e. nominally within 500\,pc), 
 \texttt{parallax\_over\_error} $> 10$, and 
 \texttt{phot\_g\_mean\_mag} $< 17$. 
This resulted in an initial sample of 1,612,527 nearby stars, shown in the color--period diagram in Figure \ref{fig1} (left).  No correction for interstellar reddening has been applied in our analysis, since typical extinction is small within 500\,pc. 

To remove e.g. subgiants and white dwarfs from the sample, we restrict our analysis to stars near the approximate main sequence. We defined an empirical main sequence locus using a running median in $M_G = G + 5\log_{10}(\varpi/100\,\mathrm{mas})$, and select stars between 0.9~mag brighter and 0.3~mag fainter than this locus. 
We further require \texttt{ruwe}~$< 1.4$ to remove sources with poor single-star astrometric solutions, and discard sources flagged as blended
(\texttt{blended}~$\neq 0$), or as likely double-lined spectroscopic binaries
(\texttt{rv\_assumed\_sb2}). These cuts leave 1,071,498 stars in the sample.
We have not attempted to explicitly remove eclipsing binaries from the sample, though there are suggested approaches provided by \citet{distefano2026} using light curve analysis. These contaminants are expected to be concentrated at short periods, well below the period gap examined in this analysis.

Period searches with \gaia time series are known to produce spurious detections clustered at characteristic periods set by the scanning law \citep{holl2023}, the most prominent of which in DR4 are observed around 30.9, 41.5, and 53.7\,days \citep{distefano2026}. These are evident in our raw sample in the color, period space shown in Figure \ref{fig1} as horizontal bands in periods detected at all star colors. 
\citet{distefano2026} note that these features are strongest in their Bronze period sample, and weak or absent for periods confirmed in multiple segments (i.e. their Gold sample). However, the Gold sample requires multiple period detections over longer phases of time, and therefore preferentially excludes the longest periods where the field star gap is most notable.

Rather than limiting our analysis to the Gold sample alone, we also allow Silver and Bronze sample stars, but attempt to empirically mask out sources with spurious periods. This was done using a combination of the reported period and the star's position, since these aliases mostly result from Gaia's sampling across the sky.
 We identified narrow spikes in the period distribution using 3000 log-spaced bins between 0.3 and 60~days. Period bins were flagged if they were more than $6\sigma$ above a running 151 bin median. In total 293 period bins were flagged. Neighboring flagged bins were combined into 44 distinct period regions that were possibly contaminated. 

\gaia's sampling pattern across the sky varies mainly with ecliptic latitude, so a given
bias in rotation period can appear at specific latitudes. We therefore only masked stars at latitudes where a peak in the period distribution is actually present. We divided the sky into
$6^\circ$ bands of ecliptic latitude. In each spatial band, a period  was marked as contaminated if its star count exceeded a running median of that band's period distribution by more than $3\sigma$ (Poisson) and by more than 50\%. 
Within a contaminated piece, we removed  stars whose period rests on a single detection (\texttt{num\_valid\_segments}~$=1$), which includes any Bronze star in our sample, and those Silver stars with no second detection. Stars whose
period was recovered more than once were kept (i.e. Gold sample).

This period filtering approach removed 124,722 sources, leaving 946,776 stars in our final sample, shown in Figure~\ref{fig1} (right). Our procedure was tuned by eye to minimize the contamination in the color--period diagram. 
Faint residual stripes remain, but do not affect the broad features of the distribution we explore here.

\section{The Field Star Rotation Gap}
\label{sec:gap}

The most striking feature in both the raw and filtered data shown in Figure \ref{fig1} is the nearly parallel diagonal bands of slowly rotating stars, with a sparsely populated region in the middle. This is the rotation period gap first reported by \citet{mcquillan2013}. We believe this Gaia DR4 period sample is twice as large as previous field star period catalogs, including those of \kepler, \ktwo, TESS, and ZTF. The recovery of the rotation period gap in these independent samples, each with a very different cadence and period-search pipelines, removes any doubt that the feature is astrophysical, rather than an artifact of a particular survey or methodology.

Above the gap (i.e. the locus of stars with longer periods), we are bounded by the longest rotation periods of 60 days reported by \citet{distefano2026}. The sample is limited at the red end due to the intrinsic faintness of low-mass stars. The gap is most clearly defined for stars with $\bprp \gtrsim 1.5$\,mag. For bluer stars the two sequences converge and the period distribution is dominated by a broad population of faster rotators, though the lower edge of the gap can still be followed by eye to $\bprp\sim1.2$\,mag. 
Below the gap, the faster rotator sequence seems to disappear for red stars, at colors of $\bprp\sim2.45$\,mag, or roughly spectral type M3 \citep{pecaut2013}. This closely matches the transition point noted by \citet{lu2022}, near the fully convective boundary, and further indicates gyrochronology models must treat this regime separately from the solar-type spin-down.

\begin{figure*}[!ht]
\centering
\includegraphics[width=6.25in]{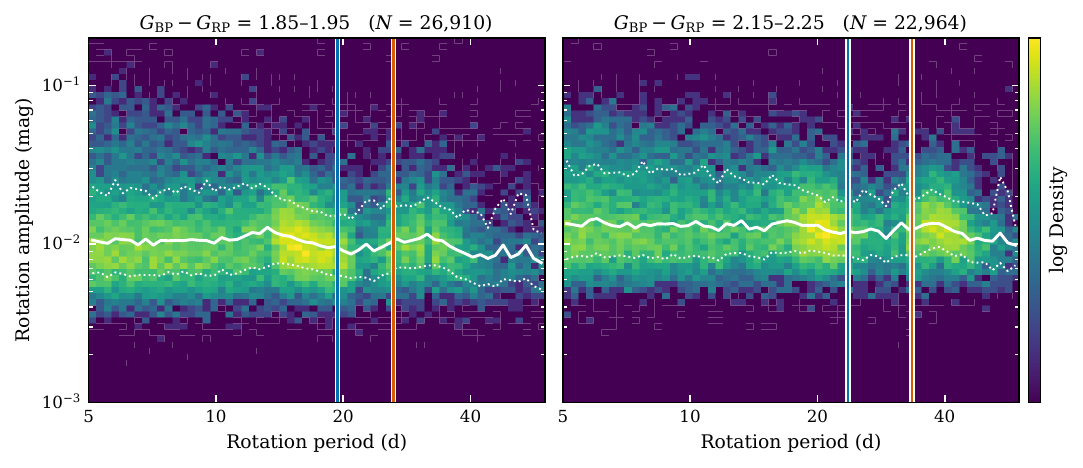}
\caption{
Density map of rotational modulation amplitude as a function of rotation period for stars in two narrow color bins, approximately spectral types M0 (left) and M2 (right). The lower and upper boundary of the rotation period gap from our log-linear fits from Figure \ref{fig1} are shown (blue and orange lines, respectively). The median (solid white line), along with the 16th and 84th percentile (dotted white lines) starspot amplitudes are indicated. We find a slight decline in typical starspot amplitudes for the older, slow rotating stars, and a very small decrease in the typical amplitudes for stars within the rotation period gap.
}
\label{fig2}
\end{figure*}

\subsection{Tracing the Gap Edges}
\label{sec:edge}

To quantify the location of the gap, we measured its lower and upper edges
in color bins 0.05~mag wide. In each bin we smoothed the distribution of
$\log\prot$ with a Gaussian kernel. The upper limit of the gap was found where the density of points dropped by 50\% from the upper locus maximum. Likewise, the lower gap limit was marked by the 50\% increase from the gap minimum towards the lower density maximum.
These measurements are shown in Figure~\ref{fig1}.

Both edges are well described by a straight line in $\log\prot$ versus
color space:
$\log_{10} P = a\,(\bprp) + b$. We fit this line over $1.65 < \bprp < 2.55$, where both edges are measured, using a standard non-linear least squares approach. We
find $(a, b) = (0.289\pm0.006,\ 0.739\pm0.013)$ for the lower edge and
$(0.350\pm0.009,\ 0.755\pm0.018)$ for the upper edge
The period gap appears to widen for redder stars, as shown by the similar fits in \citet{gordon2021}, and our edges in Gaia DR4 agree closely to their \ktwo findings. For stars redder than $\bprp = 2.55$, the lower peak is no longer detected, but the upper edge can be followed to $\bprp = 2.70$. Our sample is limited at the reddest end by a lack of detectable starspot modulations for the very faint late M dwarfs.

\subsection{Spot Amplitudes Across the Gap}

Besides the star's color and rotation periods, \gaia DR4 also provides an estimate of the mean starspot modulation amplitudes based on the light curve ranges. While this does not directly measure the total spot filling fraction across the stellar surface, it can be used to constrain the size of typical spot groups. Comparing the properties of spots for stars below, through, and above the rotation period gap may therefore help constrain the surface dynamo behavior across this enigmatic feature.

In Figure \ref{fig2} we show starspot amplitudes as a function of rotation period for two example bins of stellar color, with the gap lower and upper boundaries indicated. We chose bins of $1.85 < \bprp < 1.95$ (approximately spectral type M0) and $2.15 < \bprp < 2.25$ (spectral type M2), which both have a strong detection of the rotation period gap in Figure \ref{fig1}. We adopt the \texttt{mean\_fit\_amplitude} parameter provided by the Gaia DR4 active star sample, which finds the mean range over the entire 5 year observing baseline. The overall average starspot amplitudes reported for these two samples were 10.3 mmag and 12.8 mmag, respectively. 

In both color samples, a slight decrease in median starspot amplitude can be seen over the entire range of rotation period, though the 1$\sigma$ range is quite broad throughout. This  indicates smaller spots appear typically on older (slower rotating) stars. We note, however, that younger active stars are thought to have fully saturated dynamos, and be covered in many spot regions \citep[e.g.][]{reiners2009a}. Since the observed starspot modulation is the result of the total contrast map across the stellar surface, the fact that amplitudes remain fairly close to the overall mean for rapid rotators suggests a maximum size for individual, dominant starspot groups. Tracing modulations from individual stellar rotation cycles, using continuous data from surveys like e.g. TESS, can provide better estimates of the point-in-time starspot amplitudes.

The lower group of stars (i.e. those with periods $\sim$20 days, to the left of the gap in Figure \ref{fig2}), a small but notable decline is seen in the typical spot amplitudes as stars approach the gap. This feature is more pronounced in the earlier type stars (around M0). The gap itself does show a very slight depression in starpot amplitudes, with averages of 9.3 and 12.1 mmag for these two samples respectively. These findings are broadly in agreement with the amplitude statistics shown in \citet{distefano2026}.

A temporary lack of visible starspots has been proposed as an explanation the apparent rotation period gap of field stars \citep{reinhold2019}. The stalled spin-down trends in open clusters are in tension with this explanation, suggesting that active stars do experience changes in angular momentum loss as they approach the rotation periods connected to the gap. The broad trends in starspot amplitudes (shown here, and also in previous studies), however, indicate some change in the stellar dynamo and its detectable surface properties is at work across the gap. 


\section{Stalled Spin-down}
\label{sec:model}

\begin{figure}[]
\centering
\includegraphics[width=3.25in]{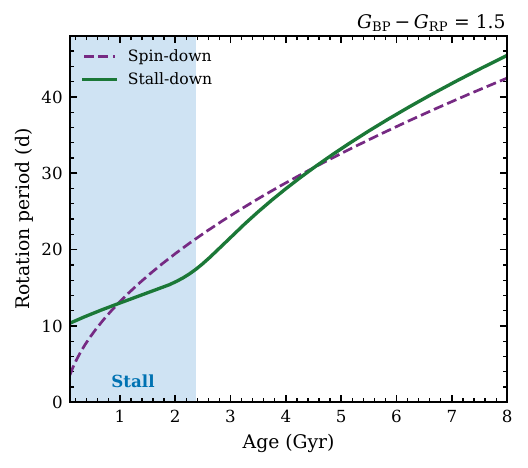}
\caption{
An illustrative example of rotation period evolution for a star with $\bprp=1.5$\,mag, comparing the classical spin-down only model (Equation \ref{eq:spindown}, dashed purple line) with the stall-down model (Equation \ref{eq:stalldown}, solid green line), using the best fit parameters for each from Table \ref{tab:coeffs}. In the stall-down model, stars lose angular momentum at a reduced rate during the stall period. After the stall, the star spins down as any star with its rotation period and mass would.
}
\label{fig3}
\end{figure}

The stalled rotation period trends observed in many open clusters, along with the period gap in field stars, indicates the need for a gyrochronology model that includes a ``stall'' in the spin-down \citep{curtis2020,gordon2021,lu2022}. Stalled spin-down naturally creates the lower period pileup observed in clusters and field stars \citep{curtis2020}. It has been argued that a stall alone cannot create the gap, and that stars must also experience a ``jump'' of accelerated spin-down once the stall ends \citep[e.g.][]{gordon2021,lu2022}. 
Here we show that the jump is not required to reproduce the field star gap. If braking is suppressed for a time, and then angular momentum loss resumes at the normal rate, the star will spin-down at a rate consistent with a younger star. The gap is therefore not caused by a ``jump'', per se, but a period of deceleration that is stronger than expected for the stars' age. 
Here we provide a basic, toy-model implementation of such a stalled spin-down law. An illustration of this model as compared to a standard \citet{skumanich1972} spin-down only approach is shown in Figure \ref{fig3}.

\subsection{The Basic Spin-down Model}
\label{sec:spin}

To produce our stalled spin-down model, we first need a base gyrochronology relation that is tuned to stellar clusters in the observed \gaia filters. We have adopted a classical gyrochronology form based on \citet{barnes2007} and \citet{angus2015}, which describes rotation empirically as a function of stellar color (rather than temperature) and age. Our basic spin-down only model is:

\begin{equation}
\begin{split}
\log_{10} P_0(c, t) =\; & k_3 x^3 + k_2 x^2 + k_1 x + k_0 \\
 & + n \log_{10}\!\left(\frac{t}{\mathrm{Gyr}}\right) ,
\end{split}
\label{eq:spindown}
\end{equation}
\noindent
where  $P_0$ is the rotation period in days, $c=\bprp$ is the standard \gaia color, $x = \log_{10} c$, and $t$ is the stellar age in Gyr.
The exponent $n$ is the braking index, with $n=0.5$ corresponding to the classical \citet{skumanich1972} law.

We fit the spin-down only model to the slow rotation sequences of six benchmark open clusters that are widely used for calibrating gyrochronology: Praesepe (0.67~Gyr), NGC~6811 (1~Gyr), NGC~752 (1.4~Gyr), NGC~6819 (2.5~Gyr), Ruprecht~147 (2.7~Gyr), and M67 (4~Gyr). For the five younger clusters, we adopt the data compiled by \citet{curtis2020}, restricted to $3900 < T_{eff} < 6200$ K, since cooler stars have not yet converged onto the
slow sequence by the age of Praesepe. 
For M67, we use the rotation periods compiled by \citet{bouma2023}, which draws on \citet{barnes2016}, \citet{dungee2022} and \citet{gruner2023}. That compilation lists effective temperatures on the \citet{curtis2020} scale, which we convert to $\bprp$ using the temperature--color relation from the \citet{curtis2020} sample. In total, we use 395 open cluster stars with $0.72 < \bprp < 2.7$.
We also include the Sun as a single additional point, with $\prot = 26.09$~d \citep{donahue1996}, $\bprp = 0.82$ \citep{casagrande2018} and an age of 4.57~Gyr \citep{bahcall1995}.

\begin{figure*}[!t]
\centering
\includegraphics[width=6.25in]{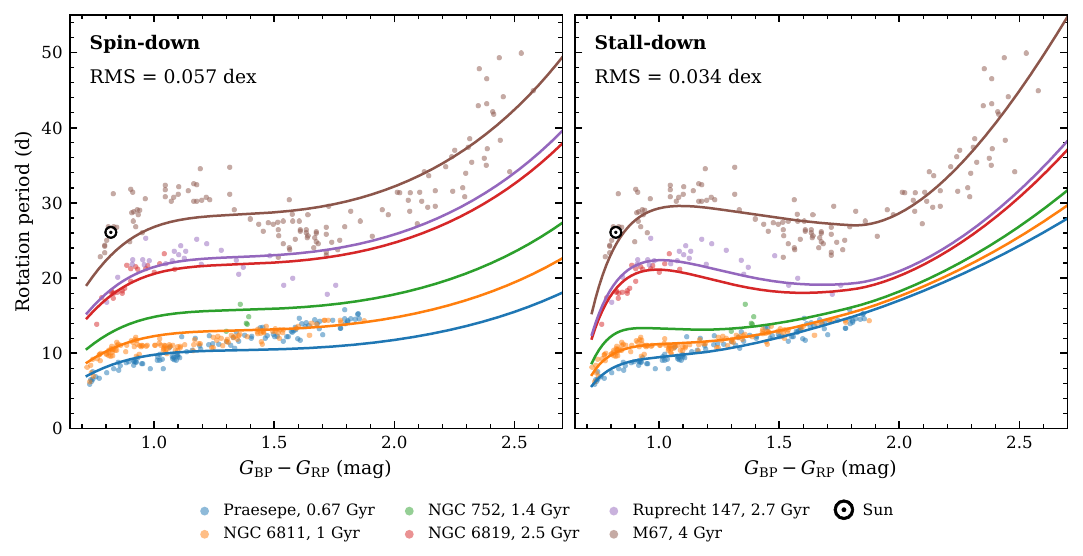}
\caption{
Rotation periods for stars in six benchmark open clusters and the Sun, compared with gyrochrones at the age of each cluster (lines of the same color) from the best fit spin-down only model (left) and the stall-down model (right). The stall-down model reproduces the near overlap of the Praesepe and NGC\,6811 sequences for K dwarfs, and the flattened sequences of the older clusters, lowering the RMS residual of the 395 cluster stars from 0.057 to 0.034\,dex.
}
\label{fig4}
\end{figure*}

We fit Equation \ref{eq:spindown} to this compilation of open cluster data using a standard nonlinear least squares approach. The best-fit coefficients are given in Table~\ref{tab:coeffs}, and the fit is shown against the compiled open clusters in Figure~\ref{fig4} (left). This spin-down only model reproduces the cluster sequences with an rms scatter of 0.057~dex and gives a solar period of 24.8~d. We emphasize that a gyrochronology model of this form is not suitable for inferring stellar ages from rotation periods, as many recent studies have made clear \citep[e.g.][]{angus2020,curtis2020,spada2020}.

\subsection{The Stall-down Model}
\label{sec:stall}

In classical spin-down, the rotation period increases at a rate inversely proportional to the period itself, $dP/dt = A^2/2P$, where $A$ is the braking coefficient. To add a temporary stall to the spin-down model, we let the star brake at a reduced rate for a time. We describe this using a relative braking rate, $f(c,t)$, which parameterizes the fraction of the classical spin-down rate for a star of that period using a logistic function:
\begin{equation}
f(c,t) = \epsilon + \frac{1-\epsilon}{1 + e^{-10\,(t/t_{\rm e} - 1)}} 
\label{eq:clockrate}
\end{equation}
\noindent
Here $\epsilon$ is the relative braking rate during the stall ($0<\epsilon(c)<1$), and $t_{\rm e}(c)$ is the age at which the stall ends. Spin-down never stops in this model, it only slows, and $f$ rises smoothly from $\epsilon$ to 1 around $t_{\rm e}$. We add this relative braking rate to the spin-down period evolution like:
\begin{equation}
\frac{dP}{dt} = f(c,t)\, \frac{A(c)^2}{2P} ,
\label{eq:newdp}
\end{equation}

\noindent
Integrating Equations \ref{eq:clockrate} and \ref{eq:newdp} gives
\begin{equation}
P(c, t)^2 = P_{\rm i}(c)^2 + A(c)^2\, \kappa(c, t) ,
\label{eq:stalldown}
\end{equation}
\noindent
where $P_{\rm i}$ is the period with which the star arrives on the slow rotation sequence, and $\kappa = \int_0^t f\, dt'$ is what we call the ``braking age'': the age the star would have if it had continued braking at the normal rate without a stall. Here $t$ and $\kappa$ are again in Gyr, $P$ and $P_{\rm i}$ in days, and $A$ has units of d\,Gyr$^{-1/2}$. 
Integrating $f(c,t)$, which gives the total braking a star has accumulated by age $t$, gives:
\begin{equation}
\kappa(c, t) = \epsilon\, t + (1-\epsilon)\, \frac{t_{\rm e}}{10} \ln\!\left[ \frac{1 + e^{10\,(t/t_{\rm e} - 1)}}{1 + e^{-10}} \right] .
\label{eq:clock}
\end{equation}
\noindent
For a star that never stalls, $\epsilon=1$, and thus $\kappa = t$. During the stall $\kappa \simeq \epsilon\, t$, and long after it $\kappa \simeq t - (1-\epsilon)\,t_{\rm e}$.

Three properties follow from this phenomenological model. First, since $\epsilon \le f \le 1$, the rotation period always increases with time, and the spin-down rate never exceeds the normal rate for a star of that period, $A^2/2P$. While the braking is stronger than expected level compared to a classical spin-down age, no jump in braking is invoked. 
Secondly, the star never returns to the track it would have followed without a stall. It remains rotationally ``younger'' than its age by $(1-\epsilon)\,t_{\rm e}$ for the rest of its spin-down life, i.e. until it reaches the broken braking limit defined by \citet{van-saders2016}. 
Thirdly, the rapid spin-down that follows the stall (Figure \ref{fig3}) is not an added ingredient. It is ordinary braking of a star whose period is short for its age. Field stars pile up at periods just below $P(t_{\rm e})$, where they wait, and are sparse just above it. This is conceptually identical to the model proposed by \citet{curtis2020}.

Four quantities in our model depend on the star's color: the period with which a star joins the slow sequence, $P_{\rm i}$; the braking coefficient, $A$; the age at which the stall ends, $t_{\rm e}$; and the relative braking rate during the stall, $\epsilon$. 
We have no physical prescription for any of these. We assume empirical functions of color, with a form set by what the cluster sequences show: blue stars near the \citet{kraft1967} break join the slow sequence at short periods and barely stall, while redder stars join at longer periods and stall for longer times. We limit our model to stars redder than the Kraft break, written here as $c_{\rm K}$, which we allow as a parameter in our fit. The four functions are
\begin{equation}
\begin{split}
P_{\rm i}(c) &= p_{\rm i}\,(c - c_{\rm K}) , \qquad t_{\rm e}(c) = \tau_{\rm e} \sqrt{c - c_{\rm K}} , \\
\epsilon(c) &= c_\epsilon / \left[ c_\epsilon + (c - c_{\rm K}) \right] , \\
A(c) &= \alpha \left[ 1 - e^{-(c - c_{\rm K})/s_\alpha} \right] \left[ 1 + \alpha_{\rm r} \max(c - 1.8,\, 0)^2 \right] .
\end{split}
\label{eq:colorfuncs}
\end{equation}
\noindent
The period $P_{\rm i}$ at which a star joins the slow sequence (i.e. jumps the gap) increases linearly with color from zero at $c_{\rm K}$, with slope $p_{\rm i}$. It reaches 10\,d at $\bprp=1.5$\,mag and 22\,d at 2.5\,mag.
The stall ends later for redder stars, and so $t_{\rm e}$, increases as the square root of the color, scaled by a coefficient $\tau_{\rm e}$, which we fit. The relative braking rate during the stall, $\epsilon$, is stronger for redder stars. We set $\epsilon=1$ at $c_{\rm K}$, and it declines smoothly for redder stars by a characteristic  color coefficient $c_\epsilon$. 

The braking coefficient, $A$, is the product of two terms needed to describe the behavior in the open clusters. The first term rises from 0 at $c_{\rm K}$, and approaches an amplitude $\alpha$ over a color scale $s_\alpha$, so that braking switches on quickly redder than the Kraft break and is nearly constant for K dwarfs. The second term is equal to 1 for stars bluer than 1.8\,mag, and increases quadratically for redder stars at a rate set by $\alpha_{\rm r}$. This quadratic increase was set manually at a color of 1.8 because the M dwarfs in M67 rotate more slowly than a constant $A$ would allow. 

We refer to Equations \ref{eq:clockrate}--\ref{eq:colorfuncs} as our ``stall-down'' model. It has seven free parameters: $c_{\rm K}$, $p_{\rm i}$, $\alpha$, $s_\alpha$, $\alpha_{\rm r}$, $\tau_{\rm e}$ and $c_\epsilon$, two more than the basic spin-down model. The base braking index is fixed at the Skumanich value of $1/2$ in Equation \ref{eq:newdp}.  Unlike models that tie the stall to a Rossby number \citep[e.g.][]{davenport2017,david2022}, no characteristic convective turnover time is needed.

As in \S\ref{sec:spin}, we again fit our stall-down model to the ensemble of cluster stars and the Sun using a non-linear least squares fitter.
The best fit parameters are given in Table \ref{tab:coeffs}, with statistical uncertainties estimated from 200 bootstrap resamples of the cluster stars. In Figure \ref{fig4} we show the stall-down model fit to our cluster sample. With only 7 free parameters, this model traces the benchmark open clusters substantially better than the spin-down prescription. The near overlap in rotation sequences for Praesepe and NGC\,6811 is reproduced, and a solar rotation period of 26.3 days is returned. As with all gyrochronology model efforts, we are in need of additional stellar clusters with intermediate ages (over 1 Gyr) and for lower mass stars.

\section{Reproducing the Field Gap}
\label{sec:test}

While a stalled spin-down model has been used to explain cluster rotation sequences, to date it has not widely been employed to describe the field star populations observed. Modeling the field is complex, as it involves understanding the demographics of the stars surveyed, the completeness and efficiency of the rotation period pipeline, and assumptions about the true underlying star formation history. Other confounders, such as tidally evolving binary stars, can further complicate the analysis \citep{fleming2019}. Though fully exploring these effects for the new sample of rotation periods from Gaia DR4 is outside the scope of this paper, here we highlight the ability of the stall-down model to describe features seen in the field stars, particularly the rotation gap.

Though the local solar neighborhood seems to have experienced bursts of star formation in the last 1-2 Gyr \citep{gallart2024}, most analysis shows the star formation history over $\sim$10 Gyr timescales has been relatively smooth and constant \citep[e.g.][]{cukanovaite2023}. Our sample of Gaia DR4 stars, limited to within 500 pc of the Sun, should include a broad mix of ages and metallicities. As noted previously, this is the reason the rotation period gap origin is not explained by star formation history alone. 

\begin{figure*}[]
\centering
\includegraphics[width=6.25in]{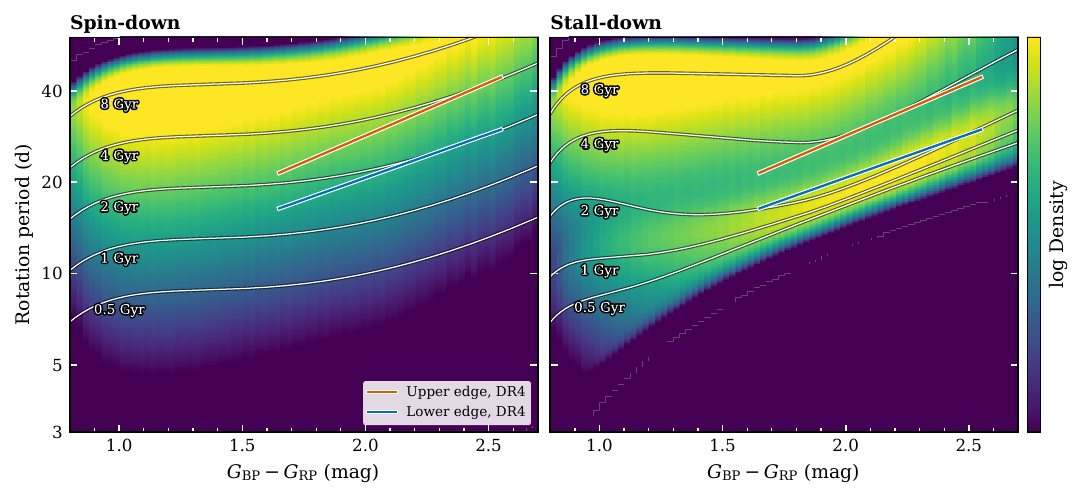}
\caption{
Simulation of field star color--period distributions. Left: The spin-down only model with a uniform distribution of ages between 0.05 and 10\,Gyr. No gap is produced. Right: The same field simulation using the stall-down model, which naturally produces a gap. The straight lines in both panels are the measured lower (blue) and upper (orange) edges of the DR4 gap from Figure \ref{fig1}. White curves are gyrochrones at the labeled ages from the two rotation models. 
}
\label{fig5}
\end{figure*}

In Figure \ref{fig5} we present the result of a highly simplified star formation history model for the field. We generated a uniform grid of stellar colors, from $0.8 \le \bprp  \le 2.7$ in bins 0.025 mag wide (76 bins total). At each color bin, we model a uniform set of ages, from 50 Myr to 10 Gyr in steps of 2 Myr (4976 bins total), and scaled the number of simulated stars at each color to match that of our final \gaia DR4 sample. This represents a simplified population of stars at all colors with uniform ages -- in effect a flat star formation history. 

Using this grid of stellar colors and ages, we compute the predicted rotation periods from our classical spin-down model in \S\ref{sec:spin}, and our new stall-down model in \S\ref{sec:stall}. In both panels we overlay lines of constant age for reference, as well as the upper and lower boundary of the field star gap we traced in \S\ref{sec:edge}. The classical spin-down model produces a smooth distribution of periods, with no gap, as expected. By contrast, the stall-down model clearly generates a gap in the simulated field. 

We emphasize that we have not explicitly fit the observed gap edges in this analysis. The field star gap can be qualitatively reproduced directly from an appropriate stall-down model fit to the clusters alone. The lower gap boundary is not perfectly traced, particularly for redder stars since the ensemble of cluster targets used in our fit lacks any M dwarfs except for in M67. The upper gap boundary is highly sensitive to the underlying field age distribution, and only Ruprecht 147 and M67 provide constraints for its shape in this model.


We present this simplified field star simulation as an example of the potential for refining and validating gyrochronology models using both stellar clusters and field stars. It is possible to forward model both the field star population simultaneously with the limited benchmark stellar cluster samples, which could be powerful for constraining the rotation period stall properties, particularly for low mass stars and at late ages. 
This requires using carefully studied stellar rotation samples (e.g. the Kepler sample), and new constraints on the local star formation history and metallicity distribution. While challenging, we believe our simulation here strongly motivates such efforts.

\section{Discussion}
\label{sec:discussion}

Using rotation periods for 1.6 million nearby main sequence stars from \gaia DR4, we have presented a first look at the rotation period gap in the largest sample of rotating field stars yet assembled. The gap is recovered in remarkable detail for K and M dwarfs, as an all-sky feature whose edges are log--linear in color. We provide updated fits to the upper and lower boundaries of the gap as observed in \gaia \bprp color, and note a clear lack of a lower (shorter period) pileup for M dwarfs. A slight decrease in the mean starspot amplitudes is found for stars crossing the gap. This rich detection of the field stellar rotation period gap, independent of other rotation period samples, motivates further development and exploration angular momentum loss and rotation evolution models.

We have presented a new phenomenological gyrochronology model, which we dub ``stall-down''. This model includes a prescription for a stalling and resuming of the rotation period evolution as a function of stellar color and time. We fit our model to an ensemble of open clusters that are commonly used for benchmarking gyrochronology relations. Here stars never fully stop their spin down, but experience a prolonged phase of reduced angular momentum loss. At some critical time or evolutionary phase, stars then resume normal wind-driven braking behavior, but at a rate consistent with a younger star. 
Although the stall-down model makes no use of a convective turnover time, the stall phase appears to end near a fixed Rossby number of ${\rm Ro}\approx0.5-0.7$ for stars with $\bprp$ between 1.2 and 2.4.

Beyond fitting the clusters, we show our stall-down model naturally produces a gap in the field stars. The gap comes directly from the stall-and-resume behavior used in our model, where stars brake at a stronger rate than their age would classically suggest, and does not require a ``jump'' in momentum loss \citep{curtis2020}. Using a simple simulation of a constant star formation history, our model generates a gap that broadly follows the edges traced in the actual \gaia DR4 field sample.
We suggest that jointly fitting open clusters and the field should become a standard component for developing stalled gyrochronology models.

\begin{deluxetable*}{lccl}
\tablecaption{Coefficients of the basic spin-down model (Equation \ref{eq:spindown}), fit to the open clusters and the Sun, and of the stall-down model (Equations \ref{eq:clockrate}--\ref{eq:colorfuncs}). Both are fit to the open clusters and the Sun only. Uncertainties are from 200 bootstrap resamples and are statistical only.  \label{tab:coeffs}}
\tablehead{\colhead{Parameter} & \colhead{Value} & \colhead{Units} & \colhead{Definition}}
\startdata
\multicolumn{4}{c}{Spin-down only} \\
\hline
$n$              & 0.5630    & \nodata & age exponent \\
$k_3$            & 7.7199    & \nodata & cubic color term  \\
$k_2$            & $-2.9532$ & \nodata & quadratic color term \\
$k_1$            & 0.4534    & \nodata & linear color term  \\
$k_0$            & 1.0892    & \nodata & constant term  \\
\hline
\multicolumn{4}{c}{Stall-down} \\
\hline
$c_{\rm K}$      & $0.6389 \pm 0.0086$ & mag               & color at which braking vanishes \\
$p_{\rm i}$      & $11.65 \pm 0.21$    & d\,mag$^{-1}$     & slope of the period on joining the slow sequence, $P_{\rm i} = p_{\rm i}\,(c - c_{\rm K})$ \\
$\alpha$              & $17.94 \pm 0.40$    & d\,Gyr$^{-1/2}$   & braking coefficient of K dwarfs \\
$s_\alpha$            & $0.1410 \pm 0.0082$ & mag               & color scale over which braking switches on redward of $c_{\rm K}$ \\
$\alpha_{\rm r}$      & $2.53 \pm 0.27$     & mag$^{-2}$        & rise of $A$ for stars redder than 1.8\,mag \\
$\tau_{\rm e}$   & $2.563 \pm 0.097$   & Gyr\,mag$^{-1/2}$ & sets the age at which the stall ends, $t_{\rm e} = \tau_{\rm e}\,(c - c_{\rm K})^{1/2}$ \\
$c_\epsilon$     & $0.232 \pm 0.012$   & mag               & color redward of $c_{\rm K}$ where the stall halves the braking rate \\
\enddata
\end{deluxetable*}

\begin{acknowledgments}

JRAD acknowledges support from the DiRAC Institute in the Department of Astronomy at the University of Washington. The DiRAC Institute is supported through generous gifts from the Charles and Lisa Simonyi Fund for Arts and Sciences, Janet and Lloyd Frink, and the Washington Research Foundation.

This work has made use of data from the European Space Agency (ESA) mission Gaia (\url{https://www.cosmos.esa.int/gaia}), processed by the Gaia Data Processing and Analysis Consortium (DPAC, \url{https://www.cosmos.esa.int/web/gaia/dpac/consortium}).

Claude Fable 5.2 was used to assist in writing analysis and plotting code, fitting the spin-down models, and validating text. The author reviewed and validated all code, results, and text.

\end{acknowledgments}

\facilities{Gaia}

\software{Python, IPython \citep{ipython},
NumPy \citep{numpy},
Matplotlib \citep{matplotlib},
SciPy \citep{scipy},
Pandas \citep{pandas},
Astropy \citep{astropy},
Claude \citep{claude_fable_5_2}}

\bibliography{references}{}
\bibliographystyle{aasjournalv7}

\end{document}